\documentclass[preprint,aps,nofootinbib]{revtex4-2}
\usepackage{amsmath,amssymb}
\usepackage{txfonts}
\usepackage{mathrsfs}
\usepackage{braket}
\usepackage{graphicx}

\begin{document}

\title{Anomalous Energy-Current Peaks in Quantum Spin Chains: Transport-Channel Opening in the Weak-Coupling Limit}
\author{Keito Koshitani}
\email{sk24571c@st.omu.ac.jp}
\author{Ayumu Sugita}
\affiliation{Department of Physics and Electronics, Osaka Metropolitan University, Osaka 599-8531, Japan}

\begin{abstract}
We study energy transport in boundary-driven quantum spin chains in the limit of weak
spin--spin interactions and weak system--bath couplings. The steady-state energy current
shows sharp peaks as a function of the bath temperature, which become narrower with
increasing system size. The gap of the reduced Liouvillian remains open across the current
peaks. The peaks originate from avoided level crossings of an effective Hamiltonian, where
the hybridization of eigenstates drastically changes their coupling to the two heat baths.
Away from the crossings, magnetization-lowering transitions from one crossing state are
driven predominantly by one bath and those from the other state by the other bath, which
suppresses energy transfer through these channels. Near the crossings, the hybridized states
couple to both baths, and transport channels open. A minimal three-level model captures this
mechanism. The effective Hamiltonian reduces to an XXZ chain with boundary fields for a
broad class of spin chains with nearest-neighbor interactions, implying that the mechanism
is not specific to a particular microscopic model.
\end{abstract}

\maketitle

\section{Introduction}
\label{sec:introduction}

Understanding how microscopic dynamics gives rise to steady transport is a central problem
in nonequilibrium statistical mechanics. Boundary-driven quantum spin chains provide a
setting for studying this problem~\cite{landi}. When the two ends of a chain are coupled to
heat baths at different temperatures, the resulting nonequilibrium steady state (NESS) can
carry an energy current. We describe the reduced dynamics of the chain using a quantum
master equation~\cite{kubo,breuer}. Following Ref.~\cite{ishida}, we treat both the
spin--spin interactions and the system--bath couplings as weak and obtain the leading-order
NESS perturbatively.

In this paper, we report an anomalous peak in the energy current of this NESS: as the
temperature of one bath is varied, the current shows a sharp peak on top of its smooth
increase. Here, ``anomalous'' refers to this sharp peak as a function of the bath
temperature, not to a size-dependent conductivity. The peak becomes sharper as the chain
becomes longer, while its position does not change. In open quantum systems, sharp changes
of the steady state are commonly associated with dissipative critical phenomena, where the
Liouvillian gap closes and critical slowing down occurs~\cite{kessler,minganti}. We show
that this is not the case here: the gap remains open at the peak, and the peak has a
different origin.

Peaks of the spin current associated with level degeneracies or avoided crossings have been
reported for boundary-driven XXZ chains in strong or nonuniform external
fields~\cite{lenarcic,lee}, and avoided crossings are known to strongly modify the heat
current in a small ring of interacting spins coupled to two heat baths~\cite{xu}. In these
studies, the crossings are reached by tuning the Hamiltonian of the system. Here, the peak
appears as a function of the bath temperature alone, and we trace it to an exchange of the
bath coupling between the crossing eigenstates.

Our analysis is based on two properties of the leading-order NESS in the weak-coupling
limit. First, the NESS is determined by a classical master equation for the populations of
the eigenstates of an effective Hamiltonian $H_{\mathrm{eff}}$, whose rates depend only on
the eigenvectors of $H_{\mathrm{eff}}$. Second, for spin-$1/2$ chains with a uniform
nearest-neighbor interaction of arbitrary form in a uniform field, $H_{\mathrm{eff}}$
reduces to the XXZ chain with boundary fields. The NESS of a broad class of chains,
including the non-integrable tilted-field Ising chain~\cite{ishida,karthik}, is thus given
by that of the XXZ chain with the corresponding parameters, so that the mechanism identified
here is not specific to a particular microscopic model.

Using this reduction, we identify the origin of the peak. The position of the peak is fixed
by $H_{\mathrm{eff}}$ alone and coincides with avoided crossings between two levels of
$H_{\mathrm{eff}}$. Removing these levels from the master equation eliminates the peak. The
crossing levels are domain-wall states whose left boundary spins point in opposite
directions, so that the magnetization-lowering transitions from one of them are driven
predominantly by one bath, while those from the other are driven predominantly by the other
bath. At the crossing, the two states hybridize and become coupled to both baths, which
opens a transport channel between the baths. A minimal three-level model built on this
picture reproduces the peak.

This paper is organized as follows. In Sec.~\ref{sec:weak}, we summarize the weak-coupling
formalism and derive the reduction to the XXZ chain. In Sec.~\ref{sec:models}, we introduce
the XXZ chain, the baths, and the tilted-field Ising chain. In Sec.~\ref{sec:results}, we
present the anomaly, the spectrum of the reduced Liouvillian, the role of the effective
Hamiltonian, and the mechanism of the peak. Section~\ref{sec:conclusion} is devoted to the
conclusion. The validity of the weak-coupling approximation is examined in
Appendix~\ref{app:validity}.

\section{Weak-Coupling Formalism}
\label{sec:weak}

In this section, we summarize the weak-coupling formalism of Refs.~\cite{ishida,senda} and
derive two consequences on which the rest of this paper is based: the leading-order steady
state depends on the system only through the eigenvectors of an effective Hamiltonian
(Sec.~\ref{subsec:leading}), and this effective Hamiltonian takes the form of the XXZ chain
for a broad class of spin chains (Sec.~\ref{subsec:XXZ}).

\subsection{Leading-order steady state}
\label{subsec:leading}

We consider a spin chain whose two ends are coupled to heat baths. The total Hamiltonian is
\begin{equation}
    H_T = H_S + H_B + \lambda H_{SB},
    \label{eq:hamiltonian}
\end{equation}
where $H_S$, $H_B$, and $H_{SB}$ are the Hamiltonians of the system, the baths, and the
system--bath interaction, respectively, and $\lambda\ll1$ is a dimensionless coupling
constant. Following Ref.~\cite{ishida}, we scale the spin--spin interaction by the same
$\lambda$,
\begin{equation}
    H_S = H_0 + \lambda H_I ,
    \label{eq:HS}
\end{equation}
where $H_0$ describes the spins in an external field and $H_I$ the interaction between them.
This scaling is what allows a temperature gradient to form inside the chain. If $H_I$ were
not weak, the thermal resistance would be concentrated at the boundaries, and the
temperature profile inside the chain would be flat~\cite{ishida}.

We write the system--bath interaction as $H_{SB}=\sum_j X_j\otimes Y_j$, where $X_j$ and
$Y_j$ are Hermitian operators acting on the system and on the baths, respectively, and each
$X_j$ acts only on a boundary spin. Within the Born--Markov
approximation~\cite{kubo,breuer}, the reduced density matrix $\rho$ of the system obeys the
Redfield-type quantum master equation $d\rho/dt=\mathcal{L}\rho$, with
\begin{equation}
    \mathcal{L} = \mathcal{L}_0 + \lambda\mathcal{L}_1 + \lambda^2\mathcal{L}_2,
    \qquad
    \mathcal{L}_0\rho = -i[H_0,\rho],
    \quad
    \mathcal{L}_1\rho = -i[H_1,\rho],
    \quad
    \mathcal{L}_2 = \mathcal{D}_L + \mathcal{D}_R .
    \label{eq:liouvillian}
\end{equation}
Here we set $\hbar=1$, and $H_1 = H_I + \bar{H}_{SB}$, where
$\bar{H}_{SB}=\sum_j X_j\langle Y_j\rangle_B$ is the system--bath interaction averaged over
the equilibrium states of the baths. The dissipators $\mathcal{D}_L$ and $\mathcal{D}_R$,
induced by the left and right baths, take the form
\begin{equation}
    \mathcal{D}\rho = -\sum_j\left[X_j,\,R_j\rho-\rho R_j^\dagger\right],
    \label{eq:dissipator_general}
\end{equation}
where the operators $R_j$ are determined by the bath correlation functions and the dynamics
of the system. At the leading order in $\lambda$, the $R_j$ are local operators on the
boundary spin, determined by the part of $H_0$ acting on that spin; in particular, they do
not depend on $H_I$~\cite{ishida}.

We expand the steady state, $\mathcal{L}\rho=0$, as
$\rho=\rho_0+\lambda\rho_1+\lambda^2\rho_2+\cdots$. Unlike in usual perturbation theory, the
zeroth-order equation $\mathcal{L}_0\rho_0=0$ alone does not determine $\rho_0$, because
$\mathcal{L}_0$ has a highly degenerate kernel. The leading-order solution is determined by
the equations up to the second order, which reduce to~\cite{ishida}
\begin{equation}
    \mathcal{L}_0\rho_0 = 0,
    \qquad
    \mathcal{P}_0\mathcal{L}_1\rho_0 = 0,
    \qquad
    \mathcal{P}_1\mathcal{L}_2\rho_0 = 0,
    \label{eq:conds}
\end{equation}
where $\mathcal{P}_0$ and $\mathcal{P}_1$ are the projections onto
$\mathrm{Ker}\,\mathcal{L}_0$ and $\mathrm{Ker}(\mathcal{P}_0\mathcal{L}_1\mathcal{P}_0)$,
respectively. We assume that these conditions determine $\rho_0$ uniquely, as in
Ref.~\cite{senda}.

We now specialize to a uniform external field. Taking the $z$ axis along the field, we write
$H_0=h\sum_{l}\sigma^z_l=hM$, where $M$ is the total magnetization; the eigenspaces of $H_0$
are thus the magnetization sectors. In this case, the first two conditions in
Eq.~(\ref{eq:conds}) require $\rho_0$ to be diagonal in the eigenbasis of the effective
Hamiltonian~\cite{ishida}
\begin{equation}
    H_{\mathrm{eff}} \equiv \sum_M \Pi_M H_1 \Pi_M ,
    \label{eq:Heff_def}
\end{equation}
where $\Pi_M$ is the projector onto the sector with magnetization $M$. In other words,
$H_{\mathrm{eff}}$ is the magnetization-conserving part of $H_1$, and its eigenstates
$\ket{M,k}$ are those of first-order degenerate perturbation theory. Within each sector, we
label them by $k=1,2,\dots$ in descending order of energy and assume that they are
nondegenerate.\footnote{Exact degeneracies of $H_{\mathrm{eff}}$ within a sector (true level
crossings) occur only at isolated points in parameter space, where the nondegeneracy
assumption fails. They do not coincide with the anomaly studied in this paper, and we found
no special behavior of the observables around them. We therefore do not treat them
separately.}

Writing $\rho_0=\sum_n p_n\ket{n}\bra{n}$ with $n=(M,k)$, the third condition becomes a
classical master equation for the populations,
\begin{equation}
    \sum_m W_{nm}\,p_m = 0,
    \qquad
    W_{nm} = 2\sum_j \mathrm{Re}\left[
        \bra{n}R_j\ket{m}\bra{m}X_j\ket{n}
        - \delta_{nm}\bra{n}X_jR_j\ket{m}
    \right],
    \label{eq:rate_eq}
\end{equation}
where the sum runs over the channels of both baths~\cite{senda}. For $n\neq m$, $W_{nm}$ is
the transition rate from $\ket{m}$ to $\ket{n}$, and $\rho_0$ is the stationary distribution
of this Markov process. We refer to $W$ as the reduced Liouvillian; its spectrum is
discussed in Sec.~\ref{subsec:res_liouvillian}.

Two remarks on the validity of this description are in order. First, the Markov
approximation used to derive the Redfield-type equation requires the density matrix in the
interaction picture to vary slowly compared with the correlation time of the baths. This
condition holds exactly for the leading-order steady state, even far from
equilibrium~\cite{ishida}. Second, the Redfield equation is in general not of the Lindblad
form, and its time evolution does not preserve positivity~\cite{hartmann,tupkary}. This
problem does not arise for the baths used in this paper, whose dissipator can be written
exactly in Lindblad form (Sec.~\ref{subsec:model_xxz}); moreover, the leading-order steady
state is a probability distribution over the eigenstates of $H_{\mathrm{eff}}$, determined
by a classical Markov process with non-negative rates, and is therefore positive by
construction.

Equation~(\ref{eq:rate_eq}) has a property that is central to this work. Since the $R_j$ are
fixed by $H_0$ and the baths alone, the rates $W_{nm}$ depend on $H_{\mathrm{eff}}$ only
through its eigenvectors; the eigenvalues of $H_{\mathrm{eff}}$ do not enter $W$ at all.
Consequently, $\rho_0$ is invariant under an overall rescaling of $H_{\mathrm{eff}}$: only
the ratios between the parameters of $H_{\mathrm{eff}}$ matter.

\subsection{Reduction to the XXZ chain}
\label{subsec:XXZ}

We now show that $H_{\mathrm{eff}}$ takes a common form for a broad class of spin chains. We
consider spin-$1/2$ chains with a uniform nearest-neighbor interaction of arbitrary form,
and assume that each bath couples to a boundary spin through single-spin operators. Then
\begin{equation}
    H_I = \sum_{l=1}^{N-1}\sum_{j,k\in\{x,y,z\}}\alpha_{jk}\,\sigma^j_l\sigma^k_{l+1},
    \qquad
    \bar{H}_{SB} = \sum_{a\in\{x,y,z\}}\left(\beta^L_a\sigma^a_1+\beta^R_a\sigma^a_N\right),
    \label{eq:HI_general}
\end{equation}
with real coefficients $\alpha_{jk}$ and $\beta^{L,R}_a$, where the $z$ axis is taken along
the external field as in Sec.~\ref{subsec:leading}. No symmetry is assumed for
$\alpha_{jk}$.

Using $\sigma^x=\sigma^++\sigma^-$ and $\sigma^y=-i(\sigma^+-\sigma^-)$, the interaction on
each bond is decomposed as
\begin{align}
    \sum_{j,k}\alpha_{jk}\,\sigma^j\sigma^k
    ={}& (\alpha_{xx}+\alpha_{yy})(\sigma^+\sigma^-+\sigma^-\sigma^+)
       + i(\alpha_{xy}-\alpha_{yx})(\sigma^+\sigma^--\sigma^-\sigma^+)
       + \alpha_{zz}\,\sigma^z\sigma^z
    \notag\\
    &+ (\alpha_{xx}-\alpha_{yy})(\sigma^+\sigma^++\sigma^-\sigma^-)
     - i(\alpha_{xy}+\alpha_{yx})(\sigma^+\sigma^+-\sigma^-\sigma^-)
    \notag\\
    &+ (\alpha_{xz}-i\alpha_{yz})\,\sigma^+\sigma^z
     + (\alpha_{xz}+i\alpha_{yz})\,\sigma^-\sigma^z
    \notag\\
    &+ (\alpha_{zx}-i\alpha_{zy})\,\sigma^z\sigma^+
     + (\alpha_{zx}+i\alpha_{zy})\,\sigma^z\sigma^-,
    \label{eq:bond_expansion}
\end{align}
where the first (second) operator in each product acts on site $l$ ($l+1$). The terms in the
second to fourth lines change the total magnetization and are therefore removed by the
projection in Eq.~(\ref{eq:Heff_def}). Likewise, only the $z$ components of $\bar{H}_{SB}$
survive. We thus obtain
\begin{equation}
    H_{\mathrm{eff}} = \sum_{l=1}^{N-1}\Big[
        A\,(\sigma^+_l\sigma^-_{l+1}+\sigma^-_l\sigma^+_{l+1})
      + iB\,(\sigma^+_l\sigma^-_{l+1}-\sigma^-_l\sigma^+_{l+1})
      + \alpha_{zz}\,\sigma^z_l\sigma^z_{l+1}
    \Big] - h_L\sigma^z_1 - h_R\sigma^z_N,
    \label{eq:Heff_general}
\end{equation}
with $A=\alpha_{xx}+\alpha_{yy}$, $B=\alpha_{xy}-\alpha_{yx}$, and $h_{L,R}=-\beta^{L,R}_z$.
The anisotropy within the $xy$ plane ($\alpha_{xx}\neq\alpha_{yy}$) and all off-diagonal
couplings other than $\alpha_{xy}-\alpha_{yx}$ are thus eliminated. The remaining $B$ term
is a Dzyaloshinskii--Moriya-type interaction along the $z$ axis, which arises from the
antisymmetric part of the coupling within the $xy$ plane.

The $B$ term can be eliminated by the site-dependent rotation about the $z$ axis,
\begin{equation}
    U = \exp\!\left(-i\frac{\phi}{2}\sum_{l=1}^{N} l\,\sigma^z_l\right),
    \label{eq:rotation}
\end{equation}
under which $\sigma^\pm_l\to e^{\pm il\phi}\sigma^\pm_l$ and $\sigma^z_l\to\sigma^z_l$. The
exchange terms on each bond then become
\begin{equation}
    (A\cos\phi+B\sin\phi)(\sigma^+_l\sigma^-_{l+1}+\sigma^-_l\sigma^+_{l+1})
    + i(B\cos\phi-A\sin\phi)(\sigma^+_l\sigma^-_{l+1}-\sigma^-_l\sigma^+_{l+1}),
\end{equation}
and the choice $\phi=\arg(A+iB)$ removes the second term. Since the $\sigma^z_l$ are
unchanged, the effective Hamiltonian becomes the XXZ chain with boundary fields,
\begin{equation}
    H_{\mathrm{eff}} = J\sum_{l=1}^{N-1}\left(
        \sigma^x_l\sigma^x_{l+1}+\sigma^y_l\sigma^y_{l+1}+\Delta\,\sigma^z_l\sigma^z_{l+1}
    \right) - h_L\sigma^z_1 - h_R\sigma^z_N,
    \label{eq:XXZ}
\end{equation}
with
\begin{equation}
    J=\frac{1}{2}\sqrt{(\alpha_{xx}+\alpha_{yy})^2+(\alpha_{xy}-\alpha_{yx})^2},
    \qquad
    \Delta=\frac{\alpha_{zz}}{J},
    \qquad
    h_{L,R}=-\beta^{L,R}_z .
    \label{eq:XXZ_params}
\end{equation}
When $\alpha_{xy}=\alpha_{yx}$, Eq.~(\ref{eq:XXZ_params}) reduces to
$J=|\alpha_{xx}+\alpha_{yy}|/2$ and $\Delta=2\alpha_{zz}/|\alpha_{xx}+\alpha_{yy}|$. We
exclude the case $J=0$, in which no transverse exchange remains and the eigenstates of
$H_{\mathrm{eff}}$ are product states.

The rotation does not affect the steady state, provided that the dissipator is invariant
under rotations about the $z$ axis, as is the case in this work
(Sec.~\ref{subsec:model_xxz}). The rotation $U$ commutes with $H_0$ and leaves the
$\sigma^z_l$ invariant; hence the reduced Liouvillian and all observables built from the
$\sigma^z_l$, such as the local temperatures and the energy current, are the same in the two
frames.

Equations~(\ref{eq:XXZ}) and (\ref{eq:XXZ_params}), combined with the rescaling invariance
of Sec.~\ref{subsec:leading}, are the basis of the generality of our results. In the
weak-coupling limit, the effective Hamiltonian of any spin-$1/2$ chain with a uniform
nearest-neighbor interaction in a uniform field is the XXZ chain with boundary fields. For a
given dissipator invariant under rotations about the $z$ axis, the leading-order NESS is
therefore that of the XXZ chain, and it depends only on three parameters: $\Delta$, $h_L/J$,
and $h_R/J$. Microscopically different chains that share these parameters have the same
leading-order NESS.

\section{Models}
\label{sec:models}

In this section, we specify the XXZ chain and the heat baths used in our calculations
(Sec.~\ref{subsec:model_xxz}), introduce the tilted-field Ising chain as an example of the
reduction in Sec.~\ref{subsec:XXZ} (Sec.~\ref{subsec:model_tilted}), and define the
observables (Sec.~\ref{subsec:model_obs}).

\subsection{XXZ chain and heat baths}
\label{subsec:model_xxz}

Throughout this paper, we set $h=1$ and, using the rescaling invariance of
Sec.~\ref{subsec:leading}, $J=1$. Our main model is the XXZ chain with
\begin{equation}
    H_1 = \sum_{l=1}^{N-1}\left(
        \sigma^x_l\sigma^x_{l+1}+\sigma^y_l\sigma^y_{l+1}+\Delta\,\sigma^z_l\sigma^z_{l+1}
    \right) - \Delta t_L\,\sigma^z_1 - \Delta t_R\,\sigma^z_N ,
    \label{eq:XXZ_t}
\end{equation}
for which $H_{\mathrm{eff}}=H_1$, since $H_1$ already conserves $M$. Here $t_L$ and $t_R$
are the temperature parameters of the left and right baths defined below. The boundary terms
are the mean-field terms that arise when each bath is regarded as a spin kept at the bath
temperature, $\langle\sigma^z\rangle=-t_{L,R}$, and coupled to the boundary spin through the
same interaction as the spin--spin coupling~\cite{ishida}.

In the discussion of the spectrum of $H_{\mathrm{eff}}$
(Secs.~\ref{subsec:res_position}--\ref{subsec:res_states}), the bath temperatures play no
role, and it is convenient to regard the boundary fields as independent parameters:
\begin{equation}
    H_{\mathrm{eff}} = \sum_{l=1}^{N-1}\left(
        \sigma^x_l\sigma^x_{l+1}+\sigma^y_l\sigma^y_{l+1}+\Delta\,\sigma^z_l\sigma^z_{l+1}
    \right) - h_L\sigma^z_1 - h_R\sigma^z_N .
    \label{eq:XXZ_h}
\end{equation}
The setting (\ref{eq:XXZ_t}) corresponds to $h_{L,R}=\Delta t_{L,R}$. Note that $t_{L,R}$
enter the NESS in two ways, through the boundary fields of $H_{\mathrm{eff}}$ and through
the dissipators, whereas the eigenstates of $H_{\mathrm{eff}}$ depend only on $\Delta$,
$h_L$, and $h_R$.

For the baths, we adopt the dissipator of Ref.~\cite{senda}. Each bath couples to its
boundary spin through $X_j=\sigma^j$ ($j=x,y,z$), and the dissipator acts on that spin as
\begin{equation}
    \mathcal{D}\sigma^0 = ta\,\sigma^z,
    \qquad
    \mathcal{D}\sigma^x = b\,\sigma^x,
    \qquad
    \mathcal{D}\sigma^y = b\,\sigma^y,
    \qquad
    \mathcal{D}\sigma^z = a\,\sigma^z,
    \label{eq:dissipator}
\end{equation}
where $\sigma^0$ is the identity and $t=\tanh(\beta h)$ is the temperature parameter of the
bath at inverse temperature $\beta$. This form follows from
Eq.~(\ref{eq:dissipator_general}) when the imaginary parts of the bath correlation functions
are neglected, the correlations between different spin components vanish, and the
correlations along $x$ and $y$ are identical~\cite{senda}; the last condition makes
$\mathcal{D}$ invariant under rotations about the $z$ axis. Under $\mathcal{D}$ alone, a
single spin relaxes to $\langle\sigma^z\rangle=-t$, i.e., to the canonical state at $\beta$.
We consider $0\le t\le1$, i.e., non-negative inverse temperatures, throughout this paper.

In the eigenbasis of $H_{\mathrm{eff}}$, the dissipator (\ref{eq:dissipator}) yields the
transition rates
\begin{equation}
    W_{nm} = -\frac{a}{2}\sum_{\nu=L,R}(1\mp t_\nu)\left|\bra{n}\sigma^\pm_{l_\nu}\ket{m}\right|^2
    \qquad (M_n=M_m\pm2),
    \label{eq:rates_explicit}
\end{equation}
where $\sigma^\pm=(\sigma^x\pm i\sigma^y)/2$, $l_L=1$, and $l_R=N$. Throughout this paper,
we use $a=-1$ and $b=-1/2$ for both baths, as in Ref.~\cite{senda}. Since $a=2b$, which
corresponds to the absence of pure dephasing by the baths~\cite{senda},
Eq.~(\ref{eq:rates_explicit}) gives all the nonzero rates between different eigenstates.
They are non-negative, as stated in Sec.~\ref{subsec:leading}, and connect only eigenstates
whose magnetizations differ by $\pm2$. Moreover, all rates are proportional to $a$, so that
$\rho_0$ does not depend on the value of $a$; $a$ only sets the time scale and the magnitude
of the energy current.

The dissipator (\ref{eq:dissipator}) can be written exactly in Lindblad form. With
$\mathscr{D}[A]\rho=A\rho A^\dagger-\frac{1}{2}\{A^\dagger A,\rho\}$, one verifies on the
basis $\sigma^0$, $\sigma^x$, $\sigma^y$, $\sigma^z$ that
\begin{equation}
    \mathcal{D} = -\frac{a(1-t)}{2}\,\mathscr{D}[\sigma^+]
                  -\frac{a(1+t)}{2}\,\mathscr{D}[\sigma^-]
                  +\frac{a-2b}{4}\,\mathscr{D}[\sigma^z] .
    \label{eq:lindblad}
\end{equation}
This is an identity between superoperators on the boundary spin, and therefore holds also
when $\mathcal{D}$ acts on the density matrix of the whole chain. The coefficients are
non-negative for $a\le0$ and $b\le a/2$, and the last term, which describes pure dephasing,
vanishes for $a=2b$. For the parameters used here, Eq.~(\ref{eq:lindblad}) reduces to
$\mathcal{D}=\frac{1-t}{2}\mathscr{D}[\sigma^+]+\frac{1+t}{2}\mathscr{D}[\sigma^-]$, the
local Lindblad dissipator commonly used to describe boundary baths of spin chains, and the
rates (\ref{eq:rates_explicit}) are those of the quantum jumps $\sigma^\pm_{l_\nu}$ between
the eigenstates of $H_{\mathrm{eff}}$. Consequently, the master equation
$d\rho/dt=\mathcal{L}\rho$ with Eq.~(\ref{eq:liouvillian}) can be written in Lindblad form,
and all results of this paper hold equally for this Lindblad description of the baths,
provided that the same boundary fields are included in $H_1$.

\subsection{Tilted-field Ising chain}
\label{subsec:model_tilted}

As an example of the reduction in Sec.~\ref{subsec:XXZ}, we consider the tilted-field Ising
chain studied in Ref.~\cite{ishida}. This chain is a standard non-integrable
model~\cite{karthik}, except at $\theta=0$ and $\pi/2$. In the frame where the Ising axis is
the $\tilde{z}$ axis, the Hamiltonians are
\begin{equation}
    H_0 = h\sum_{l=1}^{N}\left(\tilde\sigma^z_l\cos\theta+\tilde\sigma^x_l\sin\theta\right),
    \qquad
    H_I = \sum_{l=1}^{N-1}\tilde\sigma^z_l\tilde\sigma^z_{l+1},
    \qquad
    \bar{H}_{SB} = -\cos\theta\left(t_L\tilde\sigma^z_1+t_R\tilde\sigma^z_N\right),
    \label{eq:tilted}
\end{equation}
where $\theta$ is the angle between the field and the Ising axis. The mean-field term
follows from the same picture as in Sec.~\ref{subsec:model_xxz}: each bath is regarded as a
spin polarized along the field, whose component along the Ising axis is
$\langle\tilde\sigma^z\rangle=-t\cos\theta$.

Taking the $z$ axis along the field, $\tilde\sigma^z=\sigma^z\cos\theta-\sigma^x\sin\theta$,
we have $H_0=h\sum_l\sigma^z_l$ and, in the notation of Eq.~(\ref{eq:HI_general}),
$\alpha_{zz}=\cos^2\theta$, $\alpha_{xx}=\sin^2\theta$,
$\alpha_{xz}=\alpha_{zx}=-\sin\theta\cos\theta$, and $\beta^{L,R}_z=-t_{L,R}\cos^2\theta$,
with $\alpha_{xy}=\alpha_{yx}=0$. Equations~(\ref{eq:XXZ}) and (\ref{eq:XXZ_params}) then
give
\begin{equation}
    H_{\mathrm{eff}} = \frac{\sin^2\theta}{2}\left[
        \sum_{l=1}^{N-1}\left(
            \sigma^x_l\sigma^x_{l+1}+\sigma^y_l\sigma^y_{l+1}+\Delta\,\sigma^z_l\sigma^z_{l+1}
        \right) - \Delta t_L\,\sigma^z_1 - \Delta t_R\,\sigma^z_N
    \right],
    \qquad
    \Delta = 2\cot^2\theta ,
    \label{eq:tilted_Heff}
\end{equation}
which coincides with Eq.~(\ref{eq:XXZ_t}) up to the overall factor $\sin^2\theta/2$.

We couple the baths to this chain through the same dissipator (\ref{eq:dissipator}), defined
in the frame where the field is along the $z$ axis; this differs from Ref.~\cite{ishida}, in
which the baths couple to $\tilde\sigma^z$. With a common dissipator, the two chains have
the same leading-order NESS by the rescaling invariance of Sec.~\ref{subsec:leading}, which
we confirm numerically at finite $\lambda$ in Appendix~\ref{app:validity}. The angle
$\theta=\pi/4$ corresponds to $\Delta=2$, the value used in most of the results below. In
the transverse-field limit $\theta\to\pi/2$, $\Delta\to0$, and the temperature gradient
vanishes, as found in Ref.~\cite{ishida}.

\subsection{Observables}
\label{subsec:model_obs}

We characterize the NESS by two observables. The local temperature parameter of the $l$th
spin is defined as
\begin{equation}
    t_l \equiv -\mathrm{Tr}\left(\sigma^z_l\rho_0\right),
    \label{eq:local_temp}
\end{equation}
which equals $\tanh(\beta_l h)$ for a spin in equilibrium at inverse temperature $\beta_l$,
in accordance with the temperature parameter $t$ of the baths.

The energy current $j$ is defined as the energy flowing from the system into the left bath
per unit time; in the steady state, it equals the energy flowing from the right bath into
the system. At the leading order, the energy flowing into the system from the left bath is
$\lambda^2\mathrm{Tr}[(\mathcal{D}_L\rho_0)H_0]$. Since $\mathcal{D}_L$ acts only on site
$1$, Eq.~(\ref{eq:dissipator}) gives~\cite{senda}
\begin{equation}
    j = ah\,(t_1-t_L)
    \label{eq:current}
\end{equation}
in units of $\lambda^2$. For $t_R=0<t_L$, which is the main setting below, the left bath is
colder than the right bath, and $j>0$.

\section{Results}
\label{sec:results}

In this section, we present the leading-order NESS of the XXZ chain, Eq.~(\ref{eq:XXZ_t}).
We compute $\rho_0$ directly in the weak-coupling limit: the eigenstates $\ket{M,k}$ are
obtained by diagonalizing $H_{\mathrm{eff}}$ within each magnetization sector, and the
populations $p_n$ as the null vector of the reduced Liouvillian $W$ in
Eq.~(\ref{eq:rate_eq}). Unless otherwise stated, we set $\Delta=2$ and $t_R=0$, and vary
$t_L$. Each data point represents the NESS for a fixed set of parameters; the variation of
$t_L$ does not represent a time-dependent protocol. Since the anomaly becomes narrow as $N$
increases, the grid of $t_L$ is refined near the anomaly.

We first show the anomaly in the energy current (Sec.~\ref{subsec:res_peak}) and in the
spectrum of the reduced Liouvillian (Sec.~\ref{subsec:res_liouvillian}). We then show that
its position is determined by $H_{\mathrm{eff}}$ (Sec.~\ref{subsec:res_position}), identify
the levels responsible for it (Sec.~\ref{subsec:res_exclusion}) and the states involved
(Sec.~\ref{subsec:res_states}), and explain the mechanism (Sec.~\ref{subsec:res_mechanism}).

\subsection{Anomalous peak of the energy current}
\label{subsec:res_peak}

\begin{figure}[htbp]
    \centering
    \includegraphics[width=0.62\linewidth]{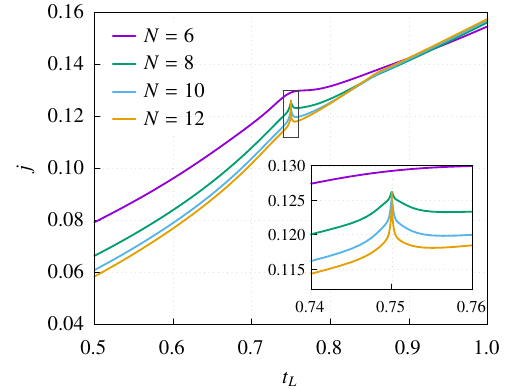}
    \caption{Energy current $j$ (in units of $\lambda^2$) as a function of the left bath
        temperature parameter $t_L$ for $N=6$, $8$, $10$, and $12$, with $\Delta=2$ and
        $t_R=0$. Inset: enlargement around the peak.}
    \label{fig:current}
\end{figure}

Figure~\ref{fig:current} shows the energy current $j$ as a function of $t_L$ for $N=6$, $8$,
$10$, and $12$. As $t_L$ increases, $j$ increases smoothly, reflecting the growing
temperature difference between the baths, except near $t_L\simeq0.75$. For $N=6$, the
current shows a broad shoulder near $t_L\simeq0.75$. For $N=8$, $10$, and $12$, a distinct
peak appears near the same value of $t_L$ and sharpens as the chain length increases. The
current at the peak is nearly the same for these three sizes. Odd $N$ show the same trend
(not shown).

\begin{figure}[htbp]
    \centering
    \includegraphics[width=0.62\linewidth]{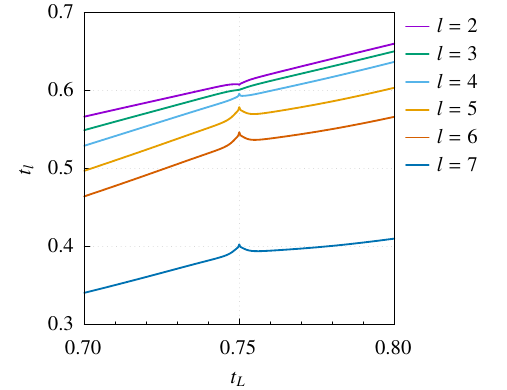}
    \caption{Local temperature parameters $t_l$ of the interior sites $l=2,\dots,7$ as
        functions of $t_L$ for $N=8$, with $\Delta=2$ and $t_R=0$.}
    \label{fig:local_temp}
\end{figure}

The anomaly is not confined to the energy current, which is determined by the boundary spin
through Eq.~(\ref{eq:current}). Figure~\ref{fig:local_temp} shows the local temperature
parameters $t_l$ of the interior sites for $N=8$. All of them show a sharp feature at the
same $t_L$ as the current peak. Near the left boundary, $t_l$ drops, i.e., the spins become
hotter; the change weakens toward the center, reverses its sign there, and is largest at
$l=5$, $6$, where $t_l$ rises. The anomaly thus involves the whole chain, with opposite
responses on its two sides.

Anomalies in the steady state of open quantum systems are often accompanied by the closing
of the Liouvillian gap. We therefore examine the spectrum of $W$ next.

\subsection{Reorganization of the reduced Liouvillian spectrum}
\label{subsec:res_liouvillian}

The reduced Liouvillian $W$ generates the relaxation toward the NESS. Its eigenvalues
$\lambda_m$ ($m=0,1,\dots$) have non-positive real parts; $\lambda_0=0$ corresponds to the
NESS, and the slowest relaxation rate, the Liouvillian gap, is given by
$\min_{m\geq1}|\mathrm{Re}\,\lambda_m|$. Since $W$ describes the slow dynamics set by the
small coupling constant $\lambda$ in Eq.~(\ref{eq:hamiltonian}), these eigenvalues are given
in units of $\lambda^2$. In open quantum systems, sharp changes of the steady state are
commonly accompanied by the closing of the Liouvillian gap, which signals critical slowing
down~\cite{kessler,minganti}.

\begin{figure}[htbp]
    \centering
    \includegraphics[width=\linewidth]{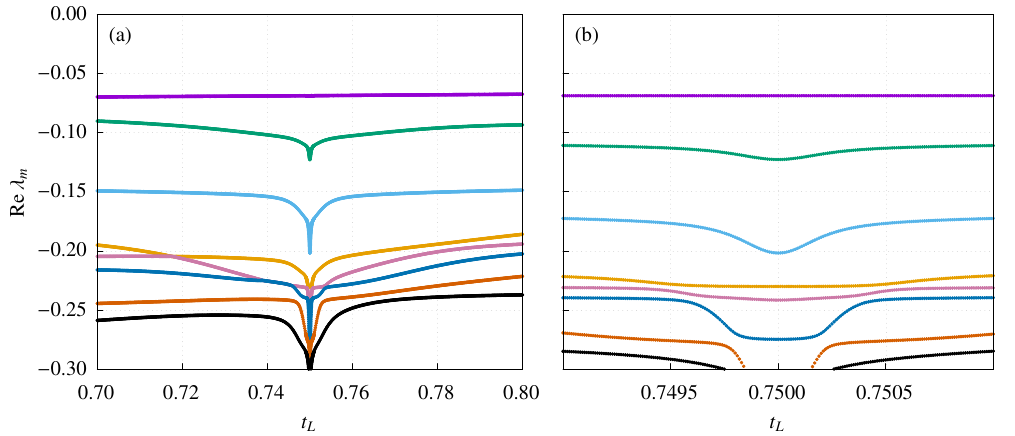}
    \caption{Real parts of the slowest eigenvalues $\lambda_m$ of the reduced Liouvillian
        $W$ as functions of $t_L$ for $N=8$, with $\Delta=2$ and $t_R=0$. The eigenvalues
        are given in units of $\lambda^2$, where $\lambda$ is the small coupling constant.
        (a) $0.70\le t_L\le0.80$. (b) Enlargement around the peak.}
    \label{fig:spectrum}
\end{figure}

Figure~\ref{fig:spectrum} shows the real parts of the slowest eigenvalues of $W$ near the
peak for $N=8$. Contrary to this expectation, the gap does not close: the slowest eigenvalue
varies smoothly across the peak. The next slow eigenvalues, in contrast, move sharply away
from zero at $t_L\simeq0.75$, in a collective rearrangement of the slow part of the
spectrum.

The spectrum also contains complex eigenvalues. In equilibrium ($t_L=t_R$), $W$ satisfies
detailed balance and its eigenvalues are real. In the NESS, detailed balance is broken, and
pairs of real eigenvalues can coalesce at exceptional points and turn into complex-conjugate
pairs. Such coalescences are found throughout the parameter range. Near the peak, they occur
repeatedly within $|t_L-0.75|\lesssim10^{-3}$, as a consequence of the rearrangement
described above, although the eigenvalues are real at the peak itself. Since they are not
specific to the peak, we do not consider them further. We return to the origin of the
rearrangement in Sec.~\ref{subsec:res_mechanism}.

\subsection{Peak position determined by the effective Hamiltonian}
\label{subsec:res_position}

We now ask what determines the position of the peak. The temperature parameter $t_L$ enters
the NESS in two ways (Sec.~\ref{subsec:model_xxz}): through the boundary field of
$H_{\mathrm{eff}}$ and through the dissipator. To separate these, we multiply the bulk part
of $H_1$ by a factor $\delta$ while keeping the boundary terms unchanged,
\begin{equation}
    H_1 = \delta\sum_{l=1}^{N-1}\left(
        \sigma^x_l\sigma^x_{l+1}+\sigma^y_l\sigma^y_{l+1}+\Delta\,\sigma^z_l\sigma^z_{l+1}
    \right) - \Delta t_L\,\sigma^z_1 - \Delta t_R\,\sigma^z_N ,
    \label{eq:delta}
\end{equation}
which changes the ratio between the boundary fields and the interaction.

\begin{figure}[htbp]
    \centering
    \includegraphics[width=\linewidth]{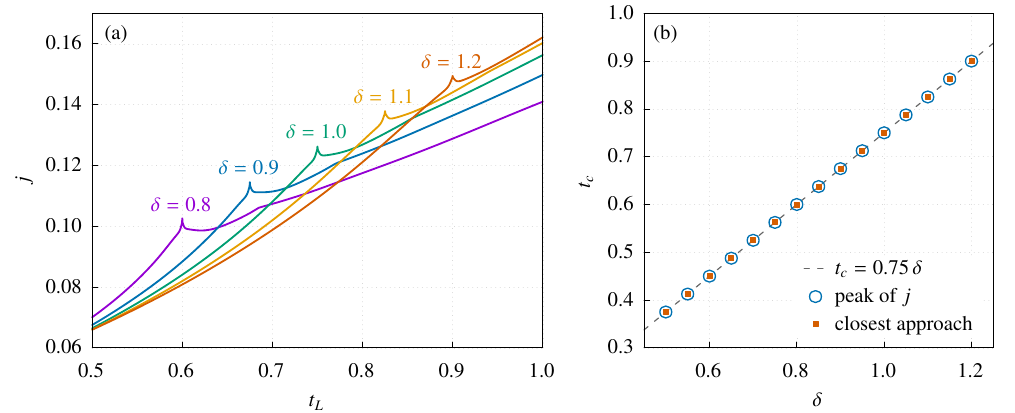}
    \caption{(a) Energy current $j$ as a function of $t_L$ for $\delta=0.8$, $0.9$, $1.0$,
        $1.1$, and $1.2$ in Eq.~(\ref{eq:delta}), with $N=8$, $\Delta=2$, and $t_R=0$. (b)
        Position of the peak $t_c$ as a function of $\delta$ (circles), together with the
        position where two levels of $H_{\mathrm{eff}}$ approach each other most closely
        (squares). The line shows $t_c=0.75\,\delta$.}
    \label{fig:delta}
\end{figure}

Figure~\ref{fig:delta}(a) shows the energy current for several values of $\delta$. The peak
moves with $\delta$, and its position $t_c$ is proportional to $\delta$,
$t_c\simeq0.75\,\delta$, as shown in Fig.~\ref{fig:delta}(b). This proportionality has a
simple meaning. By the rescaling invariance of Sec.~\ref{subsec:leading}, multiplying the
bulk part by $\delta$ is equivalent to dividing the boundary fields by $\delta$, so that the
system is described by Eq.~(\ref{eq:XXZ_h}) with $h_L=\Delta t_L/\delta$. The peak therefore
occurs at a fixed boundary field, $h_L\simeq1.5$, while the temperature parameter $t_L$ in
the dissipator varies with $\delta$. The position of the peak is thus determined by
$H_{\mathrm{eff}}$ alone, not by the baths.

Correspondingly, two levels of $H_{\mathrm{eff}}$ within a magnetization sector approach
each other closely at the same position [squares in Fig.~\ref{fig:delta}(b)]. We identify
these levels in Sec.~\ref{subsec:res_exclusion}. In the following, we use the representation
(\ref{eq:XXZ_h}) when discussing the spectrum of $H_{\mathrm{eff}}$; for $\Delta=2$ and
$h_R=0$, the peak corresponds to $h_L\simeq1.5$.

\begin{figure}[htbp]
    \centering
    \includegraphics[width=0.62\linewidth]{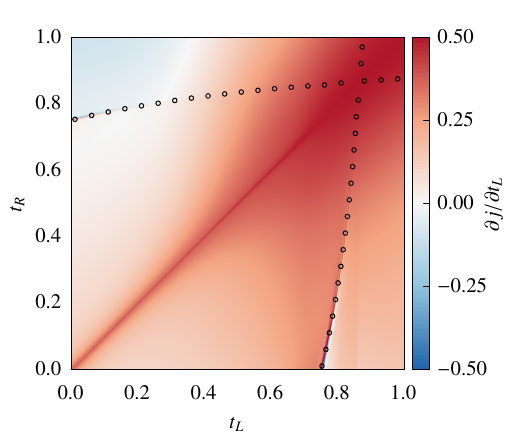}
    \caption{Derivative of the energy current $\partial j/\partial t_L$ in the $(t_L,t_R)$
        plane, $0\le t_L,t_R\le1$, for $N=8$ and $\Delta=2$. Open circles: points of closest
        approach of the two levels of $H_{\mathrm{eff}}$ [cf.\ Fig.~\ref{fig:delta}(b)].}
    \label{fig:map}
\end{figure}

The anomaly is not restricted to $t_R=0$. Figure~\ref{fig:map} shows
$\partial j/\partial t_L$ in the $(t_L,t_R)$ plane for $N=8$. The peak of $j$ appears as
sharp lines in this plane, which extend continuously over a wide range of $t_R$. The open
circles mark the points where the two levels of $H_{\mathrm{eff}}$ shown in
Fig.~\ref{fig:delta}(b) come closest, determined numerically. They lie on the lines
throughout the plane: the coincidence of the peak with the closest approach of the levels is
not specific to $t_R=0$.

\subsection{Avoided crossing and exclusion test}
\label{subsec:res_exclusion}

\begin{figure}[htbp]
    \centering
    \includegraphics[width=\linewidth]{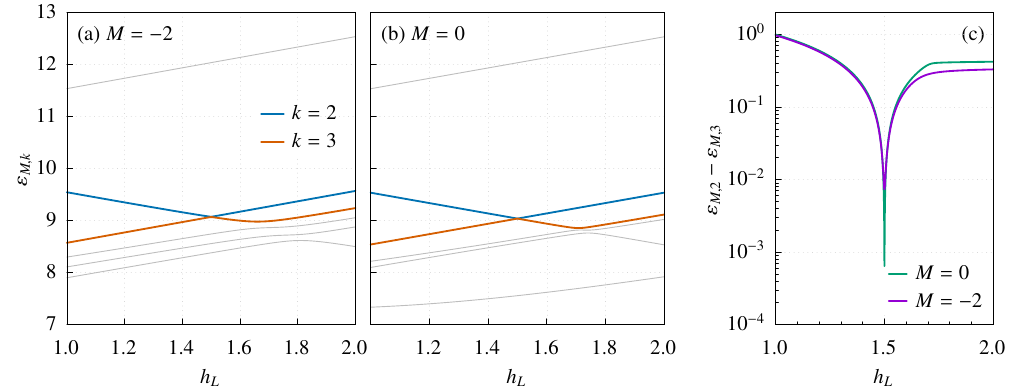}
    \caption{Avoided crossings of $H_{\mathrm{eff}}$ as functions of the boundary field
        $h_L$ for $N=8$, with $\Delta=2$ and $h_R=0$. (a),(b) Six highest levels
        $\varepsilon_{M,k}$ in the sectors (a) $M=-2$ and (b) $M=0$; the second and third
        levels are shown in color. (c) Separation $\varepsilon_{M,2}-\varepsilon_{M,3}$ in
        the two sectors.}
    \label{fig:gap}
\end{figure}

The levels that approach each other at the peak are the second and third highest levels,
$k=2$ and $3$, of several magnetization sectors. Figures~\ref{fig:gap}(a) and
\ref{fig:gap}(b) show the levels of the sectors $M=-2$ and $0$ of the chain with $N=8$ as
functions of $h_L$, and Fig.~\ref{fig:gap}(c) shows the separation
$\varepsilon_{M,2}-\varepsilon_{M,3}$. In both sectors, the separation shows a sharp dip at
$h_L\simeq1.5$: the two levels undergo an avoided crossing at the boundary field where the
current peaks. The minimum separation differs between the sectors, $7.3\times10^{-3}$ for
$M=-2$ and $6.4\times10^{-4}$ for $M=0$.

To test whether these avoided crossings cause the peak, we remove the crossing levels from
the reduced Liouvillian. We delete the rows and columns of $W$ corresponding to $\ket{M,2}$
and $\ket{M,3}$, restore the conservation of probability by redefining the diagonal elements
as $W_{nn}=-\sum_{m\neq n}W_{mn}$, and compute the NESS of the reduced $W$. This removes all
transitions into and out of the two levels, while the rest of the rate network is unchanged.

The energy current in this test has to be evaluated from the transitions between the
remaining levels. Since $H_0=hM$, a transition in which the left bath lowers the
magnetization by $2$ transfers the energy $2h$ from the system into the left bath at the
leading order, and the reverse transition transfers it back. The energy current carried by
the transitions within a set $S$ of levels is thus
\begin{equation}
    j_S = 2h\sum_{\substack{n,m\in S\\ M_n=M_m-2}}\left(W^L_{nm}\,p_m-W^L_{mn}\,p_n\right),
    \label{eq:current_sub}
\end{equation}
where $W^L_{nm}$ is the contribution of the left bath ($\nu=L$) to
Eq.~(\ref{eq:rates_explicit}). When $S$ contains all levels, Eq.~(\ref{eq:current_sub})
reduces to Eq.~(\ref{eq:current}); the reduction relies on the completeness of the
eigenstates and does not hold for a subset. We therefore use Eq.~(\ref{eq:current_sub}),
with $S$ consisting of all remaining levels, to evaluate the current after the removal.

\begin{figure}[htbp]
    \centering
    \includegraphics[width=0.62\linewidth]{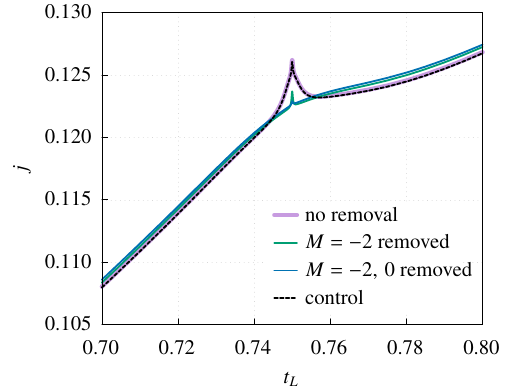}
    \caption{Energy current $j$ as a function of $t_L$ for $N=8$, with $\Delta=2$ and
        $t_R=0$: without removal, with the crossing pair ($k=2,3$) removed from the sector
        $M=-2$, with the crossing pairs removed from $M=-2$ and $0$, and with the
        non-crossing levels $k=4,5$ removed from $M=0$ (control). The current after the
        removal is evaluated from Eq.~(\ref{eq:current_sub}).}
    \label{fig:exclusion}
\end{figure}

Figure~\ref{fig:exclusion} shows the energy current with and without the removal. Removing
the crossing pair of the sector $M=-2$ already suppresses a large part of the peak, and
removing also that of $M=0$ eliminates most of it. In contrast, removing two levels that do
not undergo an avoided crossing, $k=4$ and $5$ of the sector $M=0$, leaves the peak intact
and the current almost unchanged. The small sharp peak that remains after the removal of the
pairs of $M=-2$ and $0$ comes from the sector $M=2$, whose levels $k=2$ and $3$ undergo an
avoided crossing at the same position; removing also this pair leaves a smooth curve (not
shown). The contributions of different sectors are nearly additive: the change in $j$ caused
by removing several pairs together agrees within a few percent with the sum of the changes
caused by removing them one by one. The avoided crossings of the levels $k=2$ and $3$ are
therefore the origin of the anomaly.

\subsection{States involved in the crossing}
\label{subsec:res_states}

\begin{figure}[htbp]
    \centering
    \includegraphics[width=\linewidth]{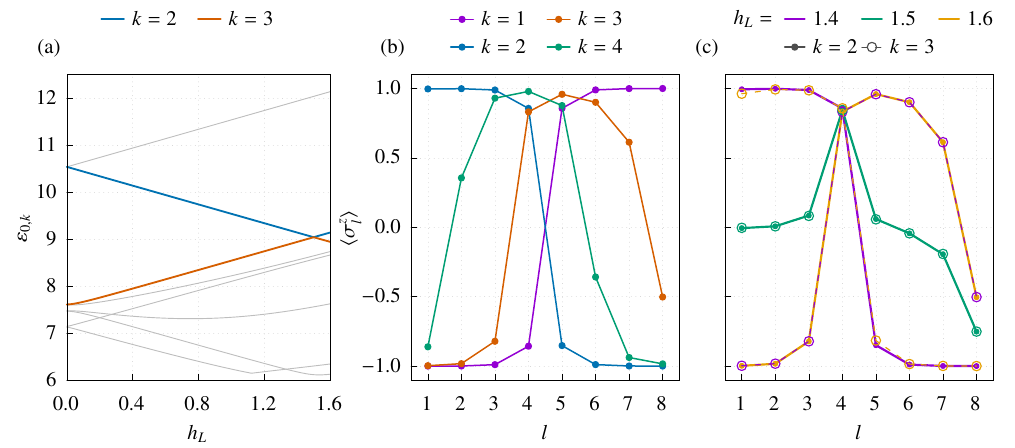}
    \caption{States involved in the crossing for $N=8$, $\Delta=2$, and $h_R=0$. (a) Highest
        levels of $H_{\mathrm{eff}}$ in the sector $M=0$ as functions of $h_L$. (b) Profiles
        $\langle\sigma^z_l\rangle$ of the four highest states at $h_L=1.3$. (c) Profiles of
        the levels $k=2$ and $3$ below ($h_L=1.4$), at ($h_L=1.5$), and above ($h_L=1.6$)
        the crossing; filled symbols with solid lines: $k=2$, open symbols with dashed
        lines: $k=3$.}
    \label{fig:states}
\end{figure}

We now identify the states involved in the crossing. Figure~\ref{fig:states}(a) shows the
highest levels of $H_{\mathrm{eff}}$ in the largest sector, $M=0$, of the chain with $N=8$
as functions of $h_L$, with $h_R=0$ and $\Delta=2$. At $h_L=0$, the levels form nearly
degenerate pairs related by the left-right reflection of the chain. The boundary field lifts
this degeneracy, and the split levels move in opposite directions, so that the second and
third levels meet at $h_L\simeq1.5$.

The nature of these states is revealed by the profiles of $\langle\sigma^z_l\rangle$ in
Fig.~\ref{fig:states}(b), taken below the crossing. The two highest states have a single
domain wall, $\downarrow\downarrow\downarrow\downarrow\uparrow\uparrow\uparrow\uparrow$ and
$\uparrow\uparrow\uparrow\uparrow\downarrow\downarrow\downarrow\downarrow$, while the next
ones have two domain walls, such as
$\downarrow\downarrow\downarrow\uparrow\uparrow\uparrow\uparrow\downarrow$ and
$\downarrow\uparrow\uparrow\uparrow\uparrow\downarrow\downarrow\downarrow$. This ordering
follows from the Ising picture, which is appropriate for $\Delta=2$: a pair of parallel
neighboring spins raises the energy by $\Delta$, so that the highest states in the sector
$M=0$ are those with the fewest domain walls. The boundary field $-h_L\sigma^z_1$ then
lowers the one-wall state with $\sigma^z_1=+1$ and raises the two-wall state with
$\sigma^z_1=-1$; these two states are the levels $k=2$ and $3$ that cross.

Across the avoided crossing, the two states exchange their profiles
[Fig.~\ref{fig:states}(c)]: above $h_L\simeq1.5$, the level $k=2$ has the two-wall profile
and $k=3$ the one-wall profile. At the crossing, the two configurations hybridize, and the
left boundary spin of both states is nearly unpolarized. Why the crossing occurs at this
particular value of $h_L$ is left for future work.

\subsection{Mechanism: exchange of the bath coupling at the crossing}
\label{subsec:res_mechanism}

\begin{figure}[htbp]
    \centering
    \includegraphics[width=\linewidth]{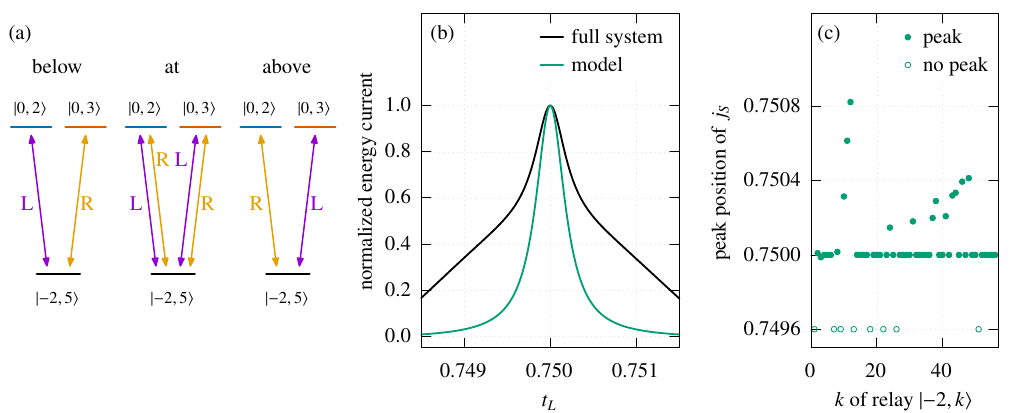}
    \caption{Three-level model for $N=8$, $\Delta=2$, and $t_R=0$. (a) The crossing levels
        $\ket{0,2}$ and $\ket{0,3}$ are connected only through the relay $\ket{-2,5}$; the
        arrows labeled L and R indicate the transitions induced by the left and right baths,
        respectively, below, at, and above the crossing. (b) Energy current $j_S$ of the
        model, Eq.~(\ref{eq:current_sub}), and the peak of the energy current $j$ of the
        full system with the smooth background subtracted, each normalized by its maximum.
        (c) Position of the peak of $j_S$ for each relay level $\ket{-2,k}$; open symbols,
        placed at the bottom, indicate relays that give no peak.}
    \label{fig:model}
\end{figure}

The exclusion test shows that the avoided crossings are necessary for the peak. To see how
they produce it, we construct a minimal rate model that contains a crossing pair. We focus
on the pair in the sector $M=0$; the pairs in the other sectors behave in the same way.
Because of the selection rule $M_n=M_m\pm2$ (Sec.~\ref{subsec:model_xxz}), the two levels of
the pair are not connected to each other by any transition; they are connected only through
levels of the adjacent sectors. The two levels alone therefore do not form a closed model.
The simplest model consists of the pair, $\ket{0,2}$ and $\ket{0,3}$, and a single relay
level $\ket{r}$ of an adjacent sector [Fig.~\ref{fig:model}(a)]. We take the relay in the
sector $M=-2$, for the reason explained below, and choose the level most strongly connected
to the pair, i.e., the level that maximizes the smaller of its two total rates (forward plus
backward) with the crossing levels. This is $\ket{-2,5}$, a state with a single domain of up
spins in the interior of the chain. The populations of the model are obtained from the
corresponding $3\times3$ block of $W$, with the diagonal elements redefined as in
Sec.~\ref{subsec:res_exclusion}.

The energy current of the model is evaluated from its transitions by
Eq.~(\ref{eq:current_sub}), with $S$ consisting of the three levels.

Figure~\ref{fig:model}(b) shows the result. The energy current of the model practically
vanishes on both sides of the crossing and shows a sharp peak at the same position as the
full system, $t_L\simeq0.75$. Its height cannot be compared with the full system, since the
populations of the model are normalized within its three levels. The width of the peak
matches the narrow central part of the full peak; the corresponding model for the crossing
pair of the sector $M=-2$, whose minimum separation is larger
(Sec.~\ref{subsec:res_exclusion}), gives a broader peak at the same position. The peak does
not depend on the particular choice of the relay: most levels of the sector $M=-2$ give a
peak at the same position [Fig.~\ref{fig:model}(c)]; only for levels that are very weakly
connected to the pair is the peak slightly shifted. The few exceptions are levels that are
practically disconnected from one of the crossing levels or are reached from both of them
only through the same bath; the reason for the latter will become clear below.

\begin{figure}[htbp]
    \centering
    \includegraphics[width=\linewidth]{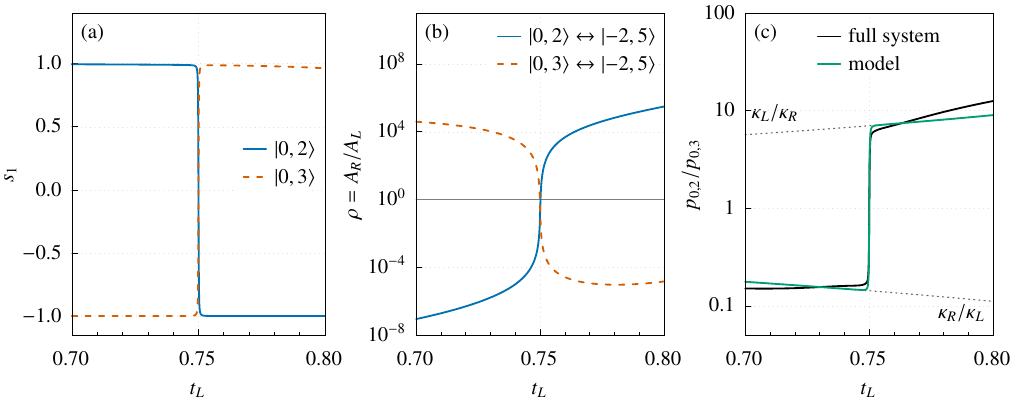}
    \caption{Exchange of the bath coupling at the crossing for $N=8$, $\Delta=2$, and
        $t_R=0$. (a) Left boundary polarization $s_1$ of $\ket{0,2}$ and $\ket{0,3}$ as a
        function of $t_L$. (b) Ratio $\rho=A_R/A_L$ of the bath weights for the transitions
        from $\ket{0,2}$ and $\ket{0,3}$ to the relay $\ket{-2,5}$. (c) Population ratio
        $p_{0,2}/p_{0,3}$ in the three-level model and in the full system; the dotted lines
        show $\kappa_R/\kappa_L$ and $\kappa_L/\kappa_R$.}
    \label{fig:coupling}
\end{figure}

Why does the energy current flow only at the crossing? The answer lies in which bath can
induce the transitions of each state. Since $\sigma^+_l\sigma^-_l=(1+\sigma^z_l)/2$, the
completeness of the eigenstates gives the sum rules
\begin{equation}
    \sum_r\left|\bra{r}\sigma^-_l\ket{n}\right|^2=\frac{1+s_l(n)}{2},
    \qquad
    \sum_r\left|\bra{r}\sigma^+_l\ket{n}\right|^2=\frac{1-s_l(n)}{2},
    \label{eq:sum_rule}
\end{equation}
where $s_l(n)=\bra{n}\sigma^z_l\ket{n}$. A bath therefore cannot lower the magnetization of
a state whose boundary spin at its end points down, nor raise it when that spin points up.
In the following, we say that a bath lowers (raises) a state when it induces a transition
from that state to the sector with the magnetization lower (higher) by $2$. Below the
crossing, the one-wall state $\ket{0,2}$ has $s_1\simeq+1$ and $s_N\simeq-1$, so that it can
be lowered only by the left bath. The two-wall state $\ket{0,3}$ has $s_1\simeq-1$ and a
partially polarized right boundary spin, so that it can be lowered only by the right bath.
This holds for the total weight of the transitions to the sector $M=-2$, and hence for all
levels of this sector that are appreciably connected to the pair, which is why we chose the
relay there. (Both baths can raise the two-wall state, so that for relays in the sector
$M=+2$ the bath of each transition depends on the relay.) Across the crossing, the two
levels exchange their profiles (Sec.~\ref{subsec:res_states}), and with them the baths that
lower them: above the crossing, $\ket{0,2}$ is lowered only by the right bath and
$\ket{0,3}$ only by the left bath [Fig.~\ref{fig:coupling}(a)]. At the crossing, the two
configurations hybridize, $s_1\simeq0$ for both levels, and each level can be lowered by
both baths.

We quantify the bath character of a transition from $\ket{n}$ to $\ket{r}$ ($M_r=M_n-2$) by
the ratio $\rho=A_R/A_L$ of the weights $A_\nu=|\bra{r}\sigma^-_{l_\nu}\ket{n}|^2$ of the
two baths. Figure~\ref{fig:coupling}(b) shows $\rho$ for the two transitions of the model.
It changes by many orders of magnitude across the crossing, so that the two transitions
exchange their baths, and the two values become comparable at the crossing. The bath
character determines the balance of the transition. By Eq.~(\ref{eq:rates_explicit}), the
ratio of the rates of the transition $\ket{n}\to\ket{r}$ and its reverse is
\begin{equation}
    \kappa\equiv\frac{W_{rn}}{W_{nr}}=\frac{(1+t_L)+\rho\,(1+t_R)}{(1-t_L)+\rho\,(1-t_R)} ,
    \label{eq:kappa}
\end{equation}
which interpolates between the Boltzmann factors of the two baths,
$\kappa_\nu=(1+t_\nu)/(1-t_\nu)=e^{2\beta_\nu h}$: $\kappa=\kappa_L$ for a transition
induced by the left bath alone ($\rho\to0$), and $\kappa=\kappa_R$ for one induced by the
right bath alone ($\rho\to\infty$). Since the three-level model contains no loop, each
transition is balanced separately in the steady state, $p_r=\kappa_n p_n$, where $\kappa_n$
is the value of Eq.~(\ref{eq:kappa}) for the transition from $\ket{n}$. Hence
\begin{equation}
    \frac{p_{0,2}}{p_{0,3}}=\frac{\kappa_{0,3}}{\kappa_{0,2}} ,
    \label{eq:pop_ratio}
\end{equation}
whatever the relay. Below the crossing, $\kappa_{0,2}\simeq\kappa_L$ and
$\kappa_{0,3}\simeq\kappa_R$, so that
$p_{0,2}/p_{0,3}\simeq\kappa_R/\kappa_L=e^{-2(\beta_L-\beta_R)h}$: through the relay,
$\ket{0,2}$ is kept in equilibrium with the left bath and $\ket{0,3}$ with the right bath.
Above the crossing, the ratio is inverted [Fig.~\ref{fig:coupling}(c)]. The populations of
the crossing pair in the full system show the same exchange.

This also explains the energy current. For a single transition
$\ket{n}\leftrightarrow\ket{r}$ that is balanced in the steady state,
Eqs.~(\ref{eq:rates_explicit}) and (\ref{eq:current_sub}) give the energy current carried by
it,
\begin{equation}
    j_{nr}=-ah\,(p_n+p_r)\,\frac{A_LA_R}{A_L+A_R}\,(t_L-t_R).
    \label{eq:current_pair}
\end{equation}
The current is driven by the temperature difference, and its prefactor is symmetric in the
two baths: it is small if either of the weights $A_L$ and $A_R$ is small, and, for a given
total weight, largest when the two are comparable. A transition induced by a single bath
($\rho\to0$ or $\rho\to\infty$) therefore brings its two levels into equilibrium with that
bath but carries no energy between the baths. Away from the crossing, both transitions of
the model are of this kind [Fig.~\ref{fig:coupling}(b)], and the energy current of the
model, the sum of Eq.~(\ref{eq:current_pair}) over its two transitions, practically
vanishes, although the two crossing levels are kept at different temperatures. At the
crossing, $\rho$ is of order unity for both transitions. Such a transition bridges the two
baths: the magnetization of the system can be lowered by one bath and raised back by the
other, so that energy is carried from one bath to the other. The energy current therefore
flows only where the two configurations are hybridized, i.e., in a narrow range of $t_L$
around the avoided crossing, which shrinks as the minimum separation of the levels
decreases.

In the full system, the crossing pair is connected to many levels of the adjacent sectors at
once, each forming a channel of this kind. The transitions to the levels most strongly
connected to the pair, $k=4$--$6$ of the sector $M=-2$, carry the largest part of the
contribution of this pair to the peak. The relay $\ket{-2,5}$ of the three-level model
carries the largest part among them. The crossing pairs of the other sectors act in the same
way through their own transitions, consistent with the near additivity of their
contributions (Sec.~\ref{subsec:res_exclusion}).

The mechanism can be summarized as follows. Away from the crossing, the two crossing states
have opposite boundary spins at the left end, so that each of them is connected to the lower
adjacent sector predominantly through one bath. The two states are then kept in equilibrium
with different baths, but no energy flows between the baths through them. At the crossing,
the two states hybridize, their left boundary spins are depolarized, and each of them is
connected to the adjacent sector through both baths. A transport channel between the baths
opens, and the energy current shows a peak. Since this is determined by the eigenvectors of
$H_{\mathrm{eff}}$, the position of the peak is fixed by $H_{\mathrm{eff}}$, in agreement
with Sec.~\ref{subsec:res_position}.

The same change of the rate network underlies the rearrangement of the slow spectrum in
Sec.~\ref{subsec:res_liouvillian}. When the crossing pairs of all sectors in which they
occur, $M=-2$, $0$, $2$, and $4$ for $N=8$, are removed from $W$ as in
Sec.~\ref{subsec:res_exclusion}, the slow eigenvalues vary smoothly across $t_L\simeq0.75$,
whereas the removal of the control levels leaves the rearrangement intact. The rearrangement
thus reflects the sharp change in the bath character of the transitions of the crossing
levels, rather than critical slowing down.

\section{Conclusion}
\label{sec:conclusion}

We have studied the nonequilibrium steady state of boundary-driven quantum spin chains in
the weak-coupling limit. At the leading order, the steady state is determined by a classical
master equation for the populations of the eigenstates of an effective Hamiltonian
$H_{\mathrm{eff}}$, whose rates depend only on the eigenvectors of $H_{\mathrm{eff}}$. For
spin-$1/2$ chains with a uniform nearest-neighbor interaction of arbitrary form in a uniform
field, $H_{\mathrm{eff}}$ reduces to the XXZ chain with boundary fields; an antisymmetric
coupling within the plane perpendicular to the field gives a Dzyaloshinskii--Moriya-type
term, which is removed by a rotation about the field axis. The leading-order steady state
therefore depends only on $\Delta$, $h_L/J$, and $h_R/J$, and microscopically different
chains, such as the tilted-field Ising chain and the XXZ chain, have the same steady state.
The results summarized below thus apply to all chains of this class with the corresponding
parameters.

For the XXZ chain with $\Delta=2$ and $t_R=0$, the energy current shows a sharp peak at
$t_L\simeq0.75$, which becomes sharper as $N$ increases, and the local temperatures respond
along the whole chain. The Liouvillian gap does not close at the peak; instead, the slow
part of the spectrum of the reduced Liouvillian is rearranged, so that the anomaly is not a
manifestation of critical slowing down. The position of the peak is determined by
$H_{\mathrm{eff}}$ alone, as shown by its scaling with the ratio $\delta$ of the bulk and
boundary parts, and coincides with avoided crossings of the second and third highest levels
of $H_{\mathrm{eff}}$ in several magnetization sectors, throughout the $(t_L,t_R)$ plane.
Removing the crossing levels from the reduced Liouvillian eliminates the peak, whereas
removing a pair of levels without an avoided crossing does not.

The crossing states are domain-wall configurations with one and two domain walls, whose left
boundary spins point in opposite directions. Away from the crossing, each of them is lowered
to the adjacent sector predominantly by one bath, so that the two states are kept in
equilibrium with different baths but carry no energy between them. At the crossing, the two
configurations hybridize, the left boundary spin is depolarized, and each state is coupled
to both baths: a transport channel between the baths opens, and the energy current shows a
peak. A three-level model consisting of a crossing pair and a single relay level reproduces
the peak at the correct position. The same change in the bath character of the transitions
accounts for the rearrangement of the slow spectrum.

Several questions remain open. First, why the avoided crossing occurs at the particular
boundary field $h_L\simeq1.5$ is not understood; an analytical description of the crossing
condition and of the states involved is left for future work. Second, the minimum separation
of the crossing levels decreases rapidly with $N$, so that the weak-coupling limit near the
peak requires correspondingly weaker coupling (Appendix~\ref{app:validity}); the behavior of
the anomaly for larger $N$ and in the thermodynamic limit remains to be studied. Finally,
whether a similar mechanism operates in other boundary-driven systems whose effective
Hamiltonians show avoided crossings is an interesting question for future study.

\begin{acknowledgments}
This work was supported by JST SPRING, Grant Number JPMJSP2139. We used ChatGPT (OpenAI),
Claude (Anthropic), and Gemini (Google) for drafting and revising the English text,
discussing the interpretation of the results, writing part of the numerical and plotting
codes, and checking references. The research plan, the choice of the calculations, and the
conclusions are the authors' own, and the authors take full responsibility for the content.
\end{acknowledgments}

\appendix

\section{Validity of the weak-coupling approximation}
\label{app:validity}

In the main text, we computed the leading-order NESS $\rho_0$ directly in the limit
$\lambda\to0$. Here we verify this treatment by solving the master equation at finite
$\lambda$ without expanding in $\lambda$, and we confirm numerically that the XXZ chain and
the tilted-field Ising chain have the same NESS in the weak-coupling limit
(Sec.~\ref{subsec:model_tilted}). We solve $\mathcal{L}\rho=0$ with
$\mathcal{L}=\mathcal{L}_0+\lambda\mathcal{L}_1+\lambda^2\mathcal{L}_2$ in the full
$4^N$-dimensional space of density matrices, where $\mathcal{L}_1$ contains the whole $H_1$,
including, for the tilted-field Ising chain, the terms that change the total magnetization,
and $\mathcal{L}_2$ consists of the dissipators of Sec.~\ref{subsec:model_xxz}. We then
evaluate $j=ah(t_1-t_L)$, in units of $\lambda^2$, with the resulting $\rho$.

\begin{figure}[htbp]
    \centering
    \includegraphics[width=\linewidth]{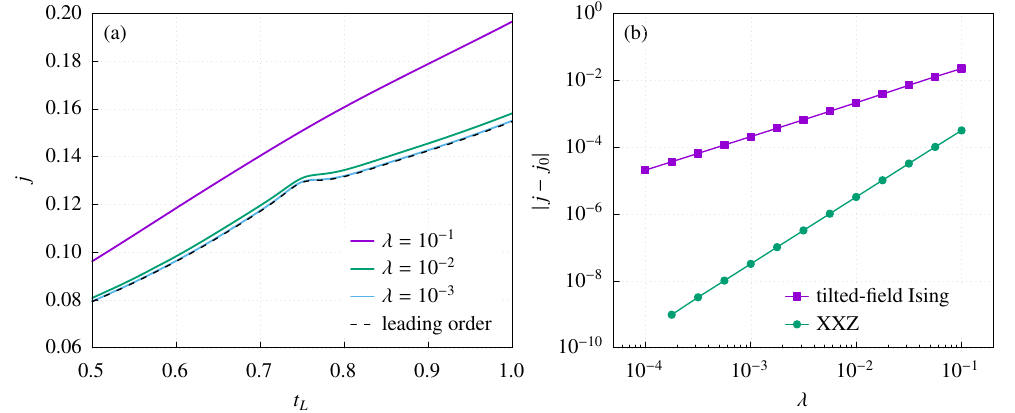}
    \caption{Approach to the weak-coupling limit for $N=6$ and $t_R=0$. (a) Energy current
        $j$ (in units of $\lambda^2$) of the tilted-field Ising chain ($\theta=\pi/4$) for
        $\lambda=10^{-1}$, $10^{-2}$, and $10^{-3}$, together with the leading-order result
        shared with the XXZ chain ($\Delta=2$). (b) Deviation of $j$ from the leading-order
        result at $t_L=0.6$ as a function of $\lambda$ for the XXZ chain and the
        tilted-field Ising chain.}
    \label{fig:validity}
\end{figure}

Figure~\ref{fig:validity} shows the result for $N=6$, with $\Delta=2$ for the XXZ chain and
$\theta=\pi/4$ for the tilted-field Ising chain. For both chains, the current approaches the
leading-order result as $\lambda$ decreases, and the two chains converge to the same curve.
The deviation from the leading-order result decreases as $\lambda^2$ for the XXZ chain and
as $\lambda$ for the tilted-field Ising chain; at $t_L=0.6$ and $\lambda=10^{-2}$, for
example, it is $3\times10^{-6}$ and $2\times10^{-3}$, respectively. The first-order
deviation of the tilted-field Ising chain comes from the terms of $H_1$ that change the
total magnetization: when these terms are removed, the deviation decreases as $\lambda^2$ as
well.

The approach to the weak-coupling limit requires that the level separations of
$\lambda H_{\mathrm{eff}}$ be large compared with the dissipative rates, which are of order
$\lambda^2$. Near an avoided crossing, this condition reads
$\lambda\ll\varepsilon_{M,2}-\varepsilon_{M,3}$. For $N=6$, the minimum separation is about
$0.09$, and the deviation near the peak, although larger, decreases at the same rate as away
from it. For larger $N$, the minimum separation decreases rapidly ($6.4\times10^{-4}$ for
$N=8$), so that the weak-coupling limit near the peak requires correspondingly smaller
$\lambda$. The results in the main text thus refer to the limit $\lambda\to0$ taken at fixed
$N$.

\end{document}